\documentclass[10pt, conference, letterpaper]{IEEEtran}
\IEEEoverridecommandlockouts

\usepackage{cite}
\usepackage[colorlinks=false]{hyperref}

\usepackage{amsmath,amssymb,amsfonts}
\usepackage{algorithmic}
\usepackage{graphicx}
\usepackage{textcomp}
\usepackage{xcolor}

\usepackage{stfloats}
\usepackage{url}
\usepackage{verbatim}

\usepackage{algorithm}
\usepackage{array}

\usepackage{epsfig}
\usepackage{epstopdf}
\graphicspath{{Pictures/}}
\usepackage{amsthm}
\usepackage{tabularx}
\usepackage{booktabs}
\usepackage{makecell}
\usepackage{multicol}
\usepackage{multirow}

\usepackage{float}

\usepackage{bbding}
\usepackage{pifont}
\usepackage[caption=false,font=small,labelfont=footnotesize]{subfig}
\usepackage{comment} 

\usepackage{bm}
\newtheorem{theorem}{Theorem}
\newtheorem{lemma}{Lemma}
\newtheorem{proposition}{Proposition}

\newtheorem{definition}{Definition}

\newtheorem{assumption}{Assumption}

\theoremstyle{remark}

\usepackage{siunitx}
\usepackage{tabularx}
\usepackage{diagbox}
\usepackage{enumitem}
\usepackage{cleveref}

\def\BibTeX{{\rm B\kern-.05em{\sc i\kern-.025em b}\kern-.08em
    T\kern-.1667em\lower.7ex\hbox{E}\kern-.125emX}}

\begin{document}

\title{Compute-Enhanced AI Worms: Modeling, Bistability, and Active Cyber Defense}


\author{\IEEEauthorblockN{Liping Tao}
\IEEEauthorblockA{\textit{Nanyang Technological University}\\
Singapore \\
liping.tao@163.com}
\and
\IEEEauthorblockN{Xiaoxi Zhang}
\IEEEauthorblockA{\textit{Sun Yat-sen University}\\
China \\
zhangxx89@mail.sysu.edu.cn}
\and
\IEEEauthorblockN{Chee Wei Tan}
\IEEEauthorblockA{\textit{Nanyang Technological University}\\
Singapore \\
cheewei.tan@ntu.edu.sg}
}

\maketitle

\begin{abstract}
Large Language Model (LLM)-powered agents can reason, invoke tools, execute code, and adapt to heterogeneous environments. When weaponized as AI worms, they can also exploit the compute resources of compromised hosts, creating a positive feedback loop in which growing computational capability accelerates further propagation. We introduce a compute-enhanced AI worm propagation model based on heterogeneous-network SIS dynamics, where compromised compute endogenously amplifies the infection rate through a concave adaptive gain. We show that although the local disease-free threshold retains the classical spectral characterization, it no longer guarantees global safety: sufficiently strong compute feedback induces bistability, allowing a compute-rich initial infection to trigger a persistent large-scale outbreak even when the baseline epidemic is locally subcritical. We then formulate a budget-constrained active cyber defense problem that jointly optimizes node protection, link removal, and compute throttling, and propose SABER (Strategic Agentic-Behavior Eradication and Response). SABER prioritizes heterogeneous defense actions using a unified topology--compute surrogate and evaluates their effectiveness through the residual fixed-point dynamics. Experiments on four network topologies show that SABER eliminates outbreaks using up to $40\%$ less defense budget than topology-only immunization, with increasing gains as compute feedback strengthens, while compute-blind defenses leave persistent endemic infection.
\end{abstract}


\section{Introduction}
\begin{figure}[t]
\centering
\includegraphics[width=0.94\columnwidth]{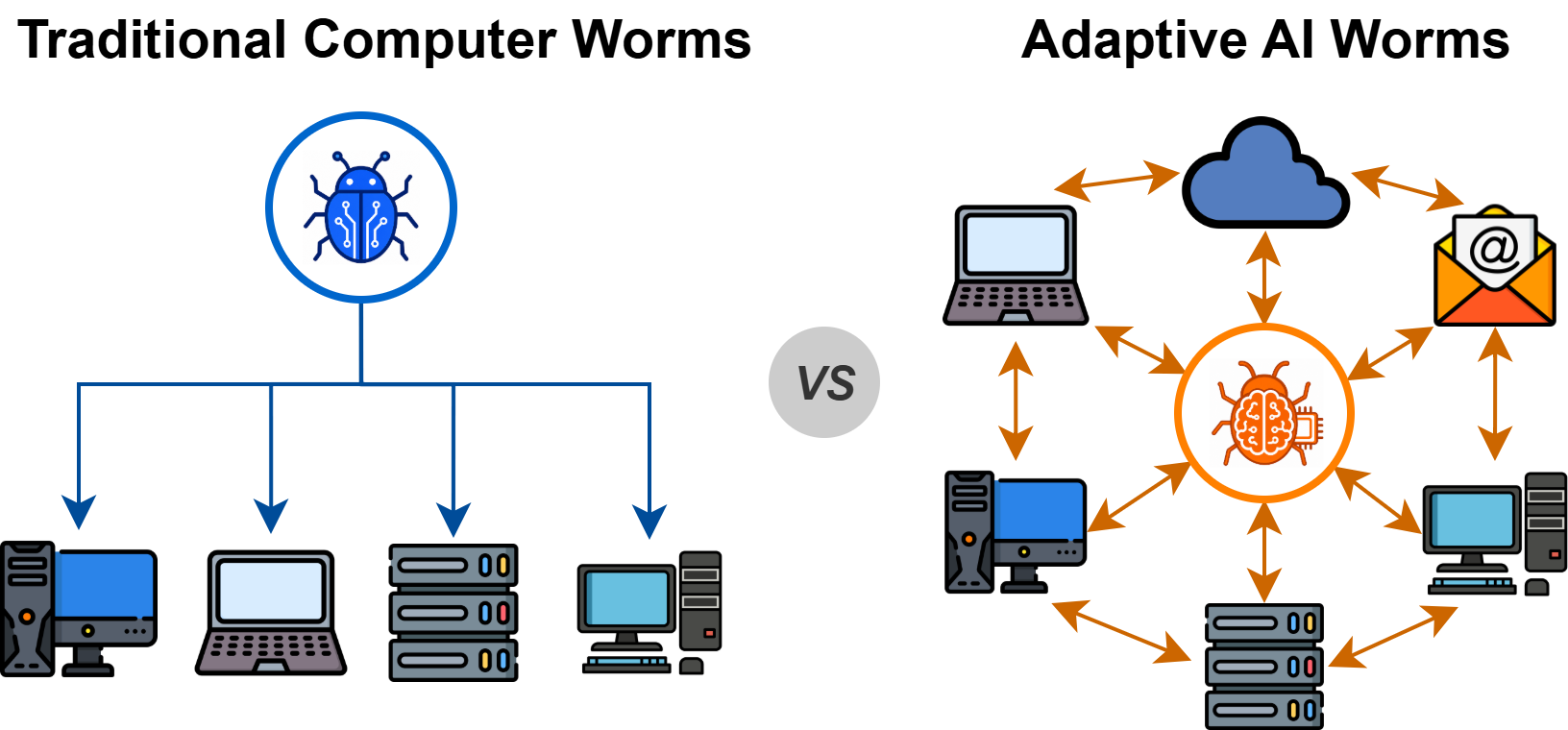}
\caption{Comparison between traditional computer worms and adaptive AI worms. Traditional worms follow largely predefined propagation logic, whereas AI worms can adapt to heterogeneous hosts and services, exploit multiple attack channels, and continuously improve attack strategies using the inference capacity of compromised hosts.}
\label{fig:aiworm_intro}
\end{figure}

Large Language Models (LLMs) are increasingly embedded into autonomous agents that can reason, invoke tools, execute code, access external services, and interact with other agents~\cite{chowa2026language,guo2024large}. Representative systems include autonomous research systems such as autoresearch~\cite{karpathy2026autoresearch} and software-engineering agents such as Codex~\cite{openai2025codex}. Recent studies have further demonstrated both self-replicating prompts that propagate across GenAI applications and adaptive \textit{AI worms} that autonomously compromise heterogeneous hosts~\cite{cohen2025here, guan2026ai, anthropic2026aireplicators}. Unlike conventional computer worms~\cite{spafford1989internet,weaver2003taxonomy,ganesh2006efficient,li2008survey}, which largely follow predefined spreading logic, AI worms can dynamically adapt their attack strategies according to target-specific observations, available tools, and reasoning capabilities (cf. Fig.~\ref{fig:aiworm_intro}). As LLM-based agents increasingly operate in closed loops involving planning, tool use, web interaction, and code execution, malware evolution may shift from static exploit execution toward adaptive search over attack strategies.


A distinctive feature of AI worms is their ability to exploit compute on compromised hosts~\cite{guan2026ai}. Modern endpoints increasingly support on-device inference engines~\cite{qu2025mobile}, allowing compromised compute-capable hosts to contribute not only a network foothold but also additional inference capacity. Recent studies show that AI agents can leverage such capacity for autonomous penetration testing, including reconnaissance, exploit generation, vulnerability analysis, and adaptive decision making~\cite{xu2024autoattacker,singer2026incalmo,fang2024llm}. Thus, compromised compute becomes an endogenous resource that can enhance future attack capability. As infections accumulate, the aggregate inference capacity available to the attacker grows, potentially strengthening subsequent attacks and creating a positive feedback loop between compromised compute and infection capability.

This feedback loop also reflects a broader debate on the economics of AI safety. Recent perspectives argue that as the cost of intelligence decreases, both attackers and defenders gain access to increasingly powerful automated reasoning and search capabilities~\cite{zhang2026bountybench}. While AI can amplify offensive capabilities through autonomous exploration of attack surfaces, it can equally enable continuous vulnerability discovery, red teaming, and automated patching~\cite{deepmind2025codemender}. Whether AI ultimately favors attackers or defenders therefore depends not only on model capability but also on how computational resources are distributed, accumulated, and utilized during an attack campaign. AI worms provide a concrete setting in which this tension becomes explicit: compromised compute directly increases the attacker's future inference budget, whereas defensive interventions seek to reclaim or suppress this computational advantage.

Classical worm and network-epidemic models generally treat spreading parameters as fixed or externally specified~\cite{kephart1991directed,wang2003epidemic,kephart1993measuring,ganesh2005effect,van2009virus}. Existing defenses rely on node immunization and topology modification~\cite{chen2016node}, preventive or recovery-resource allocation~\cite{preciado2014optimal,mai2021optimal}, or benign competing defense processes~\cite{xu2015stochastic,lu2013optimizing}. However, these models neither capture infection capability as an endogenous function of accumulated compromised compute nor account for the dynamic interplay between offensive and defensive computational resources. In particular, they do not consider compute throttling as a first-class containment mechanism that directly limits the attacker's reasoning and planning capability. This omission is consequential: under sufficiently strong compute feedback, the classical local Disease-Free Equilibrium (DFE) stability threshold~\cite{kamgang2008computation} may no longer guarantee global safety, as a sufficiently large initial infection can sustain an endemic state even when baseline propagation is locally subcritical. 


\textit{Active cyber defense}~\cite{xu2015stochastic,lu2013optimizing} is therefore motivated to coordinate topology- and compute-side interventions against adaptive outbreaks. In this paper, we develop a framework that models propagation dynamics of compute-enhanced AI worms and performs defender-initiated containment after an outbreak is detected through host protection, propagation-path disruption, and compromised-compute throttling. By explicitly modeling compromised compute as an endogenous resource that co-evolves with infection dynamics, our framework extends prior active cyber defense approaches centered on benign competing propagation and provides a principled foundation for defending against adaptive AI worms.


\textit{Contributions.}
Our main contributions are as follows:
\begin{itemize}
    \item 
    We develop a heterogeneous Susceptible--Infected--Susceptible (SIS) model in which compromised compute strengthens infection through a concave adaptive gain. We derive the seed-independent classical DFE threshold, characterize seed-dependent amplification of the effective reproduction number, and show via a homogeneous reduction that strong compute feedback can induce bistability with a finite-seed tipping point.

    \item 
    We formulate a budgeted active cyber defense problem that jointly selects node protection, link removal, and compute throttling. We develop the Strategic Agentic-Behavior Eradication and Response (SABER) algorithm. It ranks heterogeneous actions using a joint topology--compute surrogate and evaluates post-defense infection through residual fixed-point dynamics, whose extremal equilibria are established by monotone-lattice theory.

    \item 
    Experiments across four topologies, multiple graph instances, and two compute-placement regimes show that SABER achieves outbreak elimination with up to $40\%$ less budget than topology-only immunization. Its advantage grows with compute feedback, while classical SIS resource allocation and compute-blind variants retain endemic infection.
\end{itemize}

\section{Related Work}

\subsection{Computer Worms and AI Worms}
Computer worms are self-propagating programs that exploit software vulnerabilities or policy weaknesses to spread across networked hosts. Analyses of the Morris worm established autonomous host-to-host replication and its ability to exhaust network and compute resources~\cite{spafford1989internet}. Subsequent work developed worm taxonomies~\cite{weaver2003taxonomy}, investigated peer-to-peer worm propagation~\cite{zhou2005first}, and explored detection and containment methods~\cite{li2008survey,costa2005vigilante}. Despite this diversity, classical worms typically rely on predefined attack logic and fixed exploits, limiting infection capability gains through resource accumulation.

LLM-based agents introduce a more adaptive threat. They can invoke tools, maintain memory, and adapt through interaction~\cite{yang2025agentnet}, while modern malware increasingly uses AI-assisted analysis, evasion, and obfuscation~\cite{gaber2024malware}. Complementary work explores information-flow control for AI agent security~\cite{costa2025securing}. Cohen et al.~\cite{cohen2025here} demonstrated RAGworm, in which self-replicating adversarial prompts spread across interconnected GenAI applications. 
Guan et al.~\cite{guan2026ai} further developed an adaptive AI-driven worm that compromises heterogeneous hosts, generates targeted attacks, and reuses GPU resources for distributed LLM reasoning. These studies demonstrate the feasibility of adaptive AI worms but do not explicitly model the effects of accumulated compute on propagation, thresholds, equilibria, or containment. Our work addresses these network-level dynamics and their defense implications.

\subsection{Propagation Modeling and Active Cyber Defense}
Epidemiological models are widely used to study virus and worm propagation in networks. Early work adapted the SIS model to directed program-sharing graphs~\cite{kephart1991directed}, while subsequent studies connected epidemic thresholds and extinction to graph spectral structure~\cite{wang2003epidemic,ganesh2005effect,draief2006thresholds} and developed node-level mean-field models for heterogeneous SIS dynamics~\cite{van2009virus}. Network centrality and topology also facilitate epidemic source detection and contact tracing~\cite{tan2025deeptrace,yu2022epidemic,tan2023contagion}. Unlike classical models with fixed or exogenous infection rates, we incorporate compute-dependent propagation. Whereas nonlinear epidemic models exhibit bistability through nonlinear incidence or treatment limitations~\cite{hu2012analysis}, compute feedback induces bistability here, invalidating the classical global safety guarantee.

Network containment has been studied through topology modification and resource allocation. NetShield~\cite{chen2016node} selects nodes by their contribution to the graph spectral radius but ignores host-level compute. Other methods allocate preventive or corrective resources by adjusting infection and recovery rates~\cite{preciado2014optimal,jafarizadeh2023optimal}, or optimize node-level cybersecurity investments against steady-state losses~\cite{mai2021optimal}. Because these approaches treat epidemic parameters as exogenous controls, they do not explicitly account for compute throttling that directly reduces the resource stock amplifying infection. Active cyber-defense models instead introduce benign processes that compete with malicious worms~\cite{xu2015stochastic,lu2013optimizing}. Here, active cyber defense refers to defender-initiated intervention through node protection, link removal, and compromised-compute throttling.

\section{Compute-Enhanced Propagation Model and Analysis}
\label{sec:model}

\subsection{Network Model}
\label{subsec:network}
\begin{figure*}[t]
    \centering
    \includegraphics[width=\linewidth, trim={16pt 16pt 16pt 10pt}, clip]{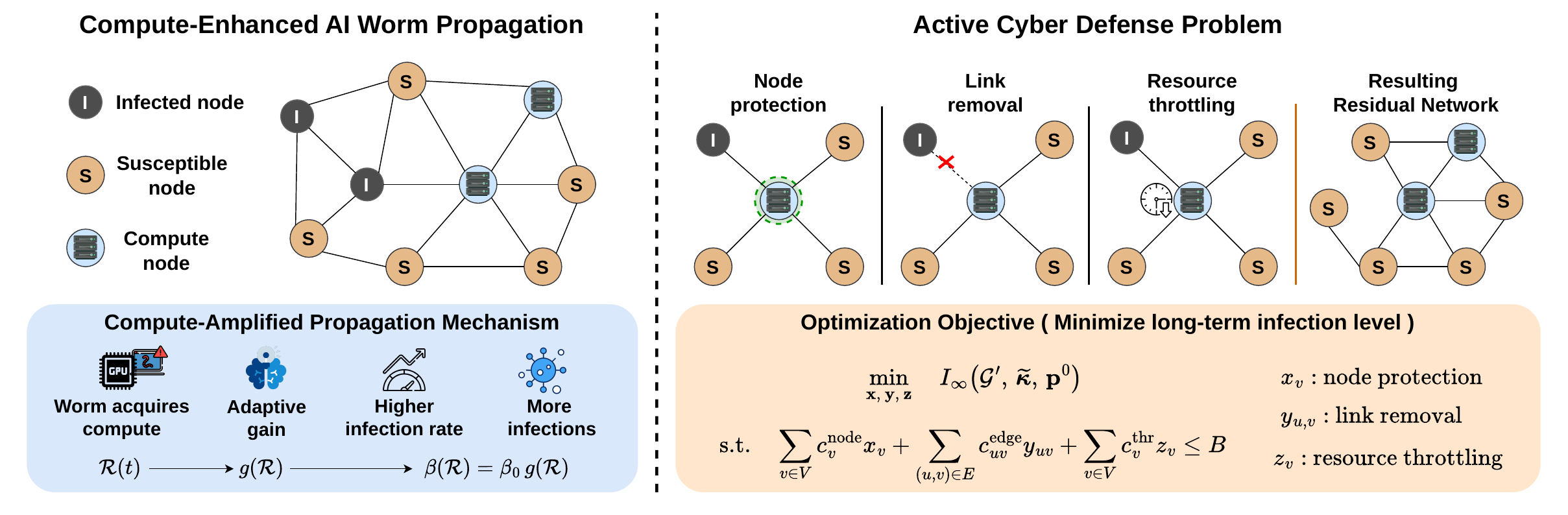}
    \caption{System overview of the proposed compute-enhanced AI worm propagation model and the active cyber defense problem. The propagation model captures how compromised compute resources amplify infection through an adaptive gain function. The problem jointly optimizes node protection, link removal, and resource throttling to reduce long-term infection under a limited budget.}
    \label{fig:AIWorm_model}
\end{figure*}

We model the target environment as an undirected graph $\mathcal G=(V,E)$, where each node $v\in V$ represents a host, machine, or agent-execution endpoint that can be compromised by the AI worm, and each edge represents a network, communication, or workflow dependency through which the worm may propagate (cf. Fig.~\ref{fig:AIWorm_model}). Let $n=|V|$, and let $\mathbf A=[a_{uv}]$ denote the adjacency matrix of $\mathcal G$, where $a_{uv}=1$ if $(u,v)\in E$ and $a_{uv}=0$ otherwise. The degree of node $v$ is $d_v=\sum_u a_{uv}$. Each node $v$ is associated with $(\kappa_v,c_v^{\mathrm{node}})$, where $\kappa_v\ge0$ denotes the effective compute capacity available to the worm at node $v$, representing resources such as GPU memory or local inference capacity, and $c_v^{\mathrm{node}}>0$ is the cost of defending $v$ through patching, isolation, or access-control enforcement. We partition $V$ into compute nodes $\mathcal V_C=\{v\in V:\kappa_v>0\}$ and regular nodes $\mathcal V_R=V\setminus\mathcal V_C$.

\subsection{Compute-Enhanced Propagation Dynamics}
\label{subsec:propagation_model}
We consider a continuous-time heterogeneous mean-field SIS model~\cite{ganesh2005effect,van2014performance} over $\mathcal G$. Let $p_v(t)\in[0,1]$ denote the probability that node $v$ is infected at time $t$. The expected computational capacity currently acquired by the worm aggregates the compromised compute over infected nodes:
\begin{equation}
    \mathcal R(t)
    =
    \sum_{v\in V}\kappa_v p_v(t).
    \label{eq:parasite_compute}
\end{equation}

\subsubsection{Adaptive Infection Gain}
Compromised compute can strengthen the reasoning and inference capabilities of an AI worm, thereby increasing its attack effectiveness~\cite{guan2026ai}. We model this through an adaptive gain $g:[0,\infty)\to[1,\infty)$ that multiplicatively amplifies the infection rate.

\begin{assumption}
\label{asmp:gain}
The adaptive infection gain $g$ is twice continuously differentiable and satisfies $g(0)=1$, $g'(\mathcal R)>0$, and $g''(\mathcal R)<0$ for all $\mathcal R\ge0$.
\end{assumption}

These conditions ensure normalization, monotone compute amplification, and diminishing returns, motivated by empirical compute-scaling behavior~\cite{kaplan2020scaling}. Our analysis applies to any $g$ satisfying Assumption~\ref{asmp:gain}. As a representative form, we use $g(\mathcal R)=1+\alpha\log(1+\mathcal R/\mathcal R_{\mathrm{ref}})$, where $\alpha>0$ controls amplification strength and $\mathcal R_{\mathrm{ref}}>0$ sets the reference compute scale. This strictly concave function~\cite{boyd2004convex} captures an approximately log-linear response over an intermediate compute regime~\cite{jones2021scaling} and reflects the common use of logarithmic utilities to model diminishing returns~\cite{kelly1998rate}.

\subsubsection{Propagation Dynamics}
The per-link infection rate of the worm is $\beta(\mathcal R(t))=\beta_0 g(\mathcal R(t))$, where $\beta_0>0$ is the baseline rate when no compromised compute is available. Following propagation models~\cite{kephart1991directed,kephart1993measuring} and SIS formulations~\cite{wang2003epidemic,ganesh2005effect,van2009virus}, the compute-enhanced propagation dynamics are:
\begin{equation}
    \frac{dp_v(t)}{dt}
    =
    \beta_0 g(\mathcal R(t))\,(1-p_v(t))
    \!\!\sum_{u\in\mathcal N(v)}\!\! a_{uv}p_u(t)
    -
    \gamma p_v(t),
    \label{eq:sis_ode}
\end{equation}
where $\mathcal N(v)=\{u:a_{uv}=1\}$ is the neighbor set of $v$, and $\gamma>0$ is the remediation rate, representing the combined effect of patch deployment, host isolation, and incident response. Equations~\eqref{eq:parasite_compute}--\eqref{eq:sis_ode} close the compute-enhanced loop $\mathcal R(t)\to\beta(\mathcal R(t))\to\text{new infections}\to\mathcal R(t)$, which is absent from classical SIS models: without compute feedback ($g\equiv1$), the model reduces to the constant-rate SIS dynamics of~\cite{wang2003epidemic,ganesh2005effect}.

\subsection{Propagation Analysis}
\label{sec:analysis}
Following the spectral-threshold analysis of SIS epidemics~\cite{wang2003epidemic,ganesh2005effect,van2014performance}, we define the effective reproduction number at time $t$ as:
\begin{equation}
    \mathcal{R}_{\mathrm{eff}}(t)
    =
    \frac{\beta(\mathcal R(t))}{\gamma}
    \lambda_{\max}(\mathbf A),
    \label{eq:Reff}
\end{equation}
where $\lambda_{\max}(\mathbf A)$ is the spectral radius of $\mathbf A$.

\subsubsection{DFE Threshold}
The DFE is the state $\mathbf p=\mathbf 0$~\cite{kamgang2008computation}. Since $\mathcal R$ vanishes at the DFE, Assumption~\ref{asmp:gain} gives $g(0)=1$, so the linearization of~\eqref{eq:sis_ode} is governed by the baseline rate $\beta_0$ and the local threshold is seed-independent.

\begin{proposition}
\label{prop:threshold}
Under Assumption~\ref{asmp:gain}, the DFE of~\eqref{eq:sis_ode} is locally asymptotically stable if $\mathcal R_0 \triangleq \frac{\beta_0}{\gamma}\lambda_{\max}(\mathbf A) <  1$ and unstable if $\mathcal R_0>1$.
\end{proposition}

\begin{proof}
Linearizing~\eqref{eq:sis_ode} at $\mathbf p=\mathbf 0$ with $g(0)=1$ gives $\mathbf J(\mathbf 0)=\beta_0\mathbf A-\gamma\mathbf I$, whose largest eigenvalue is $\beta_0\lambda_{\max}(\mathbf A)-\gamma$. The compute-feedback terms are second order in $\mathbf p$ and do not affect the linearized stability.
\end{proof}

\subsubsection{Seed-Dependent Early-Stage Amplification}
We refer to initially compromised hosts as seed nodes. Although the threshold in Proposition~\ref{prop:threshold} is seed-independent, early growth depends on the initial compromised compute $\mathcal R(0)=\sum_{v\in\mathcal V_I^0}\kappa_v$ for a deterministic seed set $\mathcal V_I^0$.

\begin{proposition}
\label{prop:seed}
Define the seed-dependent amplification number as:
\begin{equation}
    \mathcal R_{\mathrm{seed}}
    \triangleq
    \frac{\beta_0 g(\mathcal R(0))}{\gamma}
    \lambda_{\max}(\mathbf A)
    =
    g(\mathcal R(0))\,\mathcal R_0 .
    \label{eq:seed_amp}
\end{equation}
Under Assumption~\ref{asmp:gain} and $\mathcal R_0>0$, $\mathcal R_{\mathrm{seed}}\ge\mathcal R_0$, with equality if and only if $\mathcal R(0)=0$, and $\mathcal R_{\mathrm{seed}}$ is strictly increasing in $\mathcal R(0)$. Both claims follow directly from $g(\mathcal R(0))\ge g(0)=1$ and the strict monotonicity of $g$.
\end{proposition}

\begin{figure}[t]
    \centering
    \includegraphics[width=0.49\textwidth]{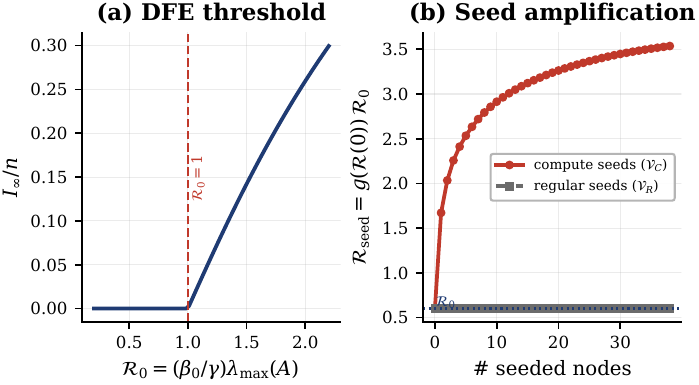}
    \caption{Local threshold and seed-dependent amplification. (a) The DFE changes stability at the classical spectral threshold $\mathcal R_0=1$. (b) Compute-rich seeds (initially compromised hosts) increase $\mathcal R_{\mathrm{seed}}=g(\mathcal R(0))\mathcal R_0$, whereas regular seeds with zero compute capacity remain at the baseline level.}
    \label{fig:threshold_seed}
\end{figure}

$\mathcal R_{\mathrm{seed}}=\mathcal R_{\mathrm{eff}}(0)$ is not a new DFE threshold; the boundary remains $\mathcal R_0=1$. It measures post-seeding amplification, explaining why compute-rich seeds in $\mathcal V_C$ drive stronger early growth than regular seeds in $\mathcal V_R$ under the same topology. Since $\mathcal R_{\mathrm{eff}}=(\beta_0\lambda_{\max}(\mathbf A)/\gamma)\,g(\mathcal R)$, Assumption~\ref{asmp:gain} implies that $\mathcal R_{\mathrm{eff}}$ is strictly increasing and concave in $\mathcal R$ (cf. Fig.~\ref{fig:threshold_seed}): compute amplification is monotone but exhibits diminishing returns, so the marginal value of denying the worm an additional compute-rich host is largest early in the outbreak.

\subsubsection{Compute-Enhanced Bistability and Tipping Point}
\label{subsec:bistability}
We next show that compute-enhanced feedback can induce bistability: the DFE may coexist with a high-infection endemic state, separated by a tipping point. To isolate this mechanism from topological heterogeneity, consider a homogeneous $d$-regular network ($d>0$) with total computational capacity $\kappa\ge0$, uniformly distributed across all nodes, i.e., $\kappa_v=\kappa/n$. Under a homogeneous infection state $p_v(t)=p(t)$ for all $v\in V$, we have $\sum_u a_{uv}p_u=dp$, $\lambda_{\max}(\mathbf A)=d$, and $\mathcal R(t)=\kappa p(t)$. Hence, \eqref{eq:sis_ode} reduces to:
\begin{equation}
\dot p
=
\beta_0 g(\kappa p)\,d\,p(1-p)-\gamma p .
\label{eq:scalar_dyn}
\end{equation}

At any positive equilibrium $p^\star\in(0,1)$, setting $\dot p=0$ and dividing by $\beta_0 d p^\star$ yields $\phi(p^\star)=\theta$, where:
\begin{equation}
    \phi(p)
    \triangleq
    g(\kappa p)(1-p),
    \qquad
    \theta
    \triangleq
    \frac{\gamma}{\beta_0 d}
    =
    \frac{1}{\mathcal R_0}.
    \label{eq:phi_def}
\end{equation}
Thus, the number of positive equilibria equals the number of intersections between $\phi$ and the level $\theta$ on $(0,1)$, and $\theta>1$ is exactly the locally subcritical regime $\mathcal R_0<1$. The qualitative shape of $\phi$ is governed by the initial compute-feedback strength:
\begin{equation}
    \mu
    \triangleq
    \frac{\kappa g'(0)}{g(0)}
    =
    \kappa g'(0).
    \label{eq:mu_def}
\end{equation}

\begin{lemma}
\label{lem:unimodal}
Let $M\triangleq\max_{p\in[0,1]}\phi(p)$. Under Assumption~\ref{asmp:gain}, $\phi(0)=1$, $\phi(1)=0$, and $\phi'$ has at most one zero on $(0,1)$, changing sign only from positive to negative. If $\mu\le1$, then $\phi$ is strictly decreasing on $(0,1)$ and $M=1$; if $\mu>1$, then $\phi$ is strictly unimodal with a unique interior maximizer $p^\dagger\in(0,1)$ and $M>1$. In particular, $M>1$ if and only if $\mu>1$.
\end{lemma}

\begin{proof}
The boundary values follow from $g(0)=1$. Differentiating gives:
\begin{align}
    \phi'(p)
    &=\kappa g'(\kappa p)(1-p)-g(\kappa p),\\
    \phi''(p)
    &=\kappa^2 g''(\kappa p)(1-p)
    -2\kappa g'(\kappa p).
\end{align}

Firstly, for $\kappa>0$, Assumption~\ref{asmp:gain} implies $\phi''(p)<0$ on $(0,1)$, so $\phi'$ is strictly decreasing. Moreover, $\phi'(0)=\mu-1$ and $\phi'(1)=-g(\kappa)<0$. If $\mu\le1$, then $\phi'(0)\le0$. Since $\phi'$ is strictly decreasing, $\phi'(p)<0$ for all $p\in(0,1)$. Consequently, $\phi$ is strictly decreasing and $M=\phi(0)=1$. If $\mu>1$, then $\phi'(0)>0$ and $\phi'(1)<0$. By continuity and strict monotonicity, $\phi'$ has a unique zero $p^\dagger\in(0,1)$, which is the unique interior maximizer of $\phi$. Since $\phi$ initially increases from $\phi(0)=1$, we obtain $M=\phi(p^\dagger)>1$. Finally, for $\kappa=0$, $\phi(p)=1-p$ is strictly decreasing and $M=1$.
\end{proof}

\begin{proposition}
\label{prop:tipping}
Consider dynamics~\eqref{eq:scalar_dyn} under Assumption~\ref{asmp:gain}, with $\phi,\theta,\mu,M$ as in~\eqref{eq:phi_def}--\eqref{eq:mu_def} and Lemma~\ref{lem:unimodal}. Excluding the non-hyperbolic cases $\theta\in\{1,M\}$, the equilibria and their stability properties are characterized as follows:
\begin{enumerate}
    \item $\theta<1$: for any $\mu$, there is a unique positive equilibrium $p_+^\star\in(0,1)$, which is locally asymptotically stable, while the DFE is unstable.

    \item $\mu\le1$ and $\theta>1$: no positive equilibrium exists, and the DFE is globally asymptotically stable on $[0,1]$.

    \item $\mu>1$ and $1<\theta<M$: there exist exactly two positive equilibria $0<p_-^\star<p^\dagger<p_+^\star<1$. The DFE $p=0$ and $p_+^\star$ are locally asymptotically stable, while $p_-^\star$ is unstable and acts as a tipping point: trajectories below $p_-^\star$ converge to the DFE, whereas those above it converge to $p_+^\star$.

    \item $\mu>1$ and $\theta>M$: no positive equilibrium exists, and the DFE is globally asymptotically stable on $[0,1]$.
\end{enumerate}

For $\mu>1$, the two positive equilibria coalesce at $p^\dagger$ through a saddle-node bifurcation at $\theta=M$. At $\theta=1$, the DFE is non-hyperbolic, marking the boundary of its local stability.
\end{proposition}

\begin{proof}
Rewrite~\eqref{eq:scalar_dyn} as:
\begin{equation}
    \dot p=f(p)
    \triangleq\beta_0 d\,p[\phi(p)-\theta].
\end{equation}
Since $f(0)=0$ and $f(1)=-\gamma<0$, the interval $[0,1]$ is positively invariant. The DFE $p=0$ always exists, while positive equilibria correspond to the roots of $\phi(p)=\theta$ on $(0,1)$. Differentiating $f(p)$ gives:
\begin{equation}
    f'(p)=\beta_0 d
    [\phi(p)-\theta+p\phi'(p)].
\end{equation}

At the DFE, we have $f'(0)=\beta_0 d(1-\theta)$, which implies local asymptotic stability for $\theta>1$ and instability for $\theta<1$. At any positive equilibrium $p^\star$, since $\phi(p^\star)=\theta$, we obtain $f'(p^\star)=\beta_0 d\,p^\star\phi'(p^\star)$. Thus, the local stability of a hyperbolic positive equilibrium is determined by the sign of $\phi'(p^\star)$. The four cases follow from the characterization of $\phi$ in Lemma~\ref{lem:unimodal}, together with $\phi(0)=1$ and $\phi(1)=0$.

\textit{Case 1: $\theta<1$.}
The level $\theta$ is crossed exactly once on the decreasing branch of $\phi$, yielding a unique positive equilibrium $p_+^\star$. Since $\phi'(p_+^\star)<0$, this equilibrium is locally asymptotically stable, while the DFE is unstable because $\mathcal R_0=1/\theta>1$.

\textit{Case 2: $\mu\le1$ and $\theta>1$.}
By Lemma~\ref{lem:unimodal}, $\phi$ is strictly decreasing with $M=1$. Hence, $\phi(p)<\theta$ for all $p\in(0,1]$, so no positive equilibrium exists. Moreover, $f(p)<0$ throughout $(0,1]$, implying that every trajectory converges to the DFE.

\textit{Case 3: $\mu>1$ and $1<\theta<M$.} 
By Lemma~\ref{lem:unimodal}, $\phi$ is strictly unimodal and crosses the level $\theta$ exactly twice, with $0<p_-^\star<p^\dagger<p_+^\star<1$. The two positive equilibria satisfy $\phi'(p_-^\star)>0$ and $\phi'(p_+^\star)<0$. Consequently, $p_-^\star$ is unstable and $p_+^\star$ is locally asymptotically stable. The DFE is also locally asymptotically stable because $\theta>1$. The signs of $f(p)$ are negative on $(0,p_-^\star)$, positive on $(p_-^\star,p_+^\star)$, and negative on $(p_+^\star,1]$. This establishes the stated convergence behavior and identifies $p_-^\star$ as the tipping point.

\textit{Case 4: $\mu>1$ and $\theta>M$.}
Since $\phi(p)\le M<\theta$ for all $p\in[0,1]$, no positive equilibrium exists. As $f(p)<0$ for all $p\in(0,1]$, every trajectory converges to the DFE.

Finally, for $\mu>1$ and $\theta=M$, the two positive equilibria coalesce at the unique interior maximizer $p^\dagger$. At this point, $\phi'(p^\dagger)=0$ and $\phi''(p^\dagger)<0$. The equilibrium equation $\phi(p)-\theta=0$ therefore satisfies the nondegeneracy and transversality conditions for a saddle-node bifurcation, with $\theta$ as the bifurcation parameter. At $\theta=1$, we have $f'(0)=0$, so the DFE is non-hyperbolic.
\end{proof}

\begin{figure}[t]
    \centering
    \includegraphics[width=0.99\linewidth]{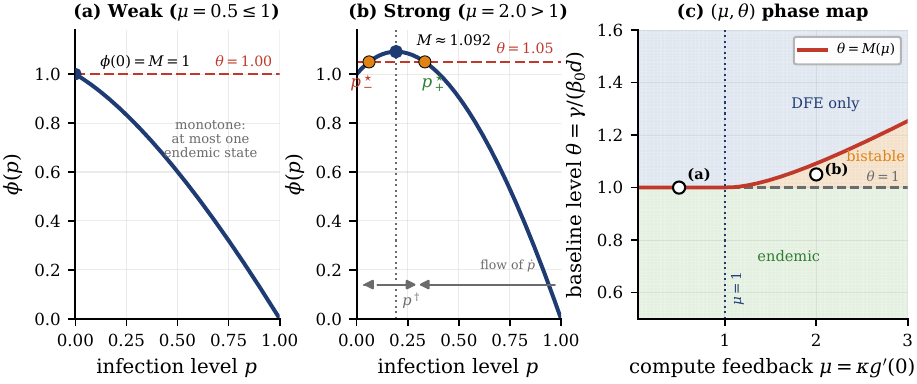}
    \caption{Compute-induced bistability and phase structure. (a) Under weak feedback ($\mu\le1$), $\phi(p)=g(\kappa p)(1-p)$ decreases monotonically with $M=1$, precluding positive equilibria for $\theta>1$. (b) Under strong feedback ($\mu>1$), $\phi$ is unimodal with $M>1$; for $1<\theta<M$, the unstable tipping point $p_-^\star$ and locally asymptotically stable endemic equilibrium $p_+^\star$ coexist. (c) The $(\mu,\theta)$ phase map for the illustrated gain parameterization, showing the endemic, bistable, and DFE-only regimes; markers (a) and (b) correspond to the first two panels.}
    \label{fig_scalar_bistability}
\end{figure}

Case~3 of Proposition~\ref{prop:tipping} identifies a security-relevant regime absent from constant-rate SIS models ($\mu=0$). Since $\theta=1/\mathcal R_0$, bistability in the homogeneous reduction occurs for $\mathcal R_c<\mathcal R_0<1$, where $\mathcal R_c\triangleq 1/M$, and requires $\mu>1$. Despite local asymptotic stability of the DFE, initial infection levels above $p_-^\star$ converge to the locally asymptotically stable endemic state $p_+^\star$ (cf. Fig.~\ref{fig_scalar_bistability}). Thus, $\mathcal R_0<1$ remains a local DFE stability criterion but no longer guarantees global safety in the bistable regime, motivating joint topology- and compute-aware defense.

\section{Active Cyber Defense: Problem Formulation and SABER Algorithm}
\label{sec:acd}

\subsection{Active Cyber Defense Problem}
\label{subsec:problem}
To contain compute-enhanced AI worms, the defender can deploy three types of countermeasures under budget $B>0$:
\begin{itemize}
    \item \textit{Node protection}: patching, immunizing, or isolating node $v$, represented by $x_v\in\{0,1\}$, at cost $c_v^{\mathrm{node}}$, removing it from the residual network and preventing infection and compute contribution.
    
    \item \textit{Link removal}: disabling link $(u,v)\in E$, represented by $y_{uv}\in\{0,1\}$, at cost $c_{uv}^{\mathrm{edge}}$. A removed link eliminates the corresponding propagation path.
    
    \item \textit{Resource throttling}: limiting compute or communication resources at node $v$, represented by $z_v\in\{0\}\cup\mathcal H$, where $\mathcal H=\{\eta_1,\ldots,\eta_L\}\subset(0,1]$ denotes discrete throttling intensities. If $z_v=\eta$, the compute capacity is reduced to $(1-\eta)\kappa_v$ at cost $c_v^{\mathrm{thr}}(\eta)$, with $c_v^{\mathrm{thr}}(0)=0$.
\end{itemize}

Let $\mathbf{x}=(x_v)_{v\in V}$, $\mathbf{y}=(y_{uv})_{(u,v)\in E}$, and $\mathbf{z}=(z_v)_{v\in V}$ denote the defense decisions. After applying $(\mathbf{x},\mathbf{y},\mathbf{z})$, the residual network is $\mathcal G'=(V',E')$, where $V'=\{v\in V:x_v=0\}$ and $E'=\{(u,v)\in E:x_u=x_v=0,\;y_{uv}=0\}$, with effective compute capacities $\widetilde{\kappa}_v=(1-z_v)\kappa_v$ for $v\in V'$. Given the observed infected seed set $\mathcal V_I^0\subseteq V$, the post-defense seed set is $\mathcal V_I'=\mathcal V_I^0\cap V'$. Let $\mathbf p^\star\in[0,1]^{|V'|}$ denote the seed-conditioned equilibrium of the post-defense dynamics initialized at $\mathbf p^0$, where $p_v^0=1$ for $v\in\mathcal V_I'$ and $0$ otherwise. The steady-state infection level is $I_\infty(\mathcal G',\widetilde{\boldsymbol\kappa},\mathbf p^0)=\mathbf 1^\top\mathbf p^\star$. The active cyber defense problem for compute-enhanced AI worms is formulated as:
\begin{equation}\label{prob:active-cyber-defense-problem}
\begin{aligned}
    \min_{\mathbf{x},\,\mathbf{y},\,\mathbf{z}} \quad
    & I_\infty\!\left(\mathcal{G}',\, \widetilde{\boldsymbol\kappa},\, \mathbf p^0\right) \\
    \text{s.t.} \quad
    & \sum_{v \in V} c_v^{\mathrm{node}} x_v
      + \sum_{(u,v) \in E} c_{uv}^{\mathrm{edge}} y_{uv}
      + \sum_{v\in V} c_v^{\mathrm{thr}}(z_v)
      \leq B, \\
    & x_v \in \{0,1\}, \quad \forall v\in V,\\
    & y_{uv} \in \{0,1\}, \quad \forall (u,v)\in E,\\
    & z_v\in\{0\}\cup\mathcal H, \quad \forall v\in V.
\end{aligned}
\end{equation}
Problem~\eqref{prob:active-cyber-defense-problem} jointly optimizes node protection, link removal, and resource throttling to minimize steady-state infection. The first constraint limits the total defense cost, while the remaining constraints specify the admissible decisions.

\subsection{SABER Algorithm}
\label{subsec:saber}
SABER (cf. Algorithm~\ref{alg:saber}) first constructs a topology--compute risk surrogate to greedily select the feasible defense action with the largest risk reduction per unit cost, and then estimates the post-defense steady-state infection level through fixed-point evaluation. It terminates when the budget is exhausted or no feasible action remains.

\subsubsection{Propagation-Risk Surrogate and Greedy Score}
\label{subsubsec:surrogate_score}
Since $I_\infty(\mathcal G',\widetilde{\boldsymbol\kappa},\mathbf p^0)$ is governed by the nonlinear compute-enhanced propagation dynamics, SABER optimizes a tractable surrogate that couples the two drivers of $\mathcal R_{\mathrm{eff}}$: residual connectivity $\lambda_{\max}(\mathbf A')$ and compromised compute.

\begin{definition}
\label{def:surrogate}
Given a residual network $\mathcal G'=(V',E')$ with residual seed set $\mathcal V_I'=\mathcal V_I^0\cap V'$ and effective capacities $\widetilde\kappa_v=(1-z_v)\kappa_v$, the residual compromised compute is $\widehat{\mathcal R}=\sum_{v\in\mathcal V_I'}\widetilde\kappa_v$ and the propagation-risk surrogate is $\Psi(\mathcal G',\widehat{\mathcal R})=g(\widehat{\mathcal R})\lambda_{\max}(\mathbf A')$, where $\mathbf A'$ is the adjacency matrix of $\mathcal G'$.
\end{definition}

By~\eqref{eq:Reff}, we have $\mathcal R_{\mathrm{eff}}=(\beta_0/\gamma)\Psi(\mathcal G',\widehat{\mathcal R})$ at the residual seed snapshot. Thus, reducing $\Psi$ directly reduces the snapshot-dependent effective reproduction number.

SABER operates on the infected-node set $\mathcal V_I^0$ observed at the defense decision time, assuming quasi-static propagation during allocation. At each step, the candidate action set is $\Omega=\Omega_V\cup\Omega_E\cup\Omega_T$, where $\Omega_V=\{\omega_v:v\in V'\}$, $\Omega_E=\{\omega_{uv}:(u,v)\in E'\}$, and $\Omega_T=\{\omega_{v,\eta}^{\mathrm{thr}}:v\in\mathcal V_I',\ z_v^*=0,\ \eta\in\mathcal H\}$ contains throttling actions for currently infected and unthrottled nodes. For $\omega\in\Omega$, let $\mathcal G'_\omega$ and $\widehat{\mathcal R}_\omega$  denote the residual network and residual compromised compute after applying $\omega$. Its marginal benefit is:
\begin{equation}
    \Delta\Psi(\omega)
    =
    \Psi(\mathcal G',\widehat{\mathcal R})
    -
    \Psi(\mathcal G'_\omega,\widehat{\mathcal R}_\omega).
    \label{eq:marginal_benefit}
\end{equation}
For node protection $\omega_v$:
\begin{equation}
    \Delta\Psi(\omega_v)
    =
    g(\widehat{\mathcal R})\lambda_{\max}(\mathbf A')
    -
    g(\widehat{\mathcal R}-\widetilde\kappa_v\mathbf 1[v\in\mathcal V_I'])
    \lambda_{\max}(\mathbf A'\ominus v),
    \label{eq:benefit_node}
\end{equation}
where $\mathbf A'\ominus v$ denotes node removal and $\mathbf 1[v\in\mathcal V_I']$ accounts for compute reduction only when $v$ is infected. 

For link removal $\omega_{uv}$, define $\mathbf E_{uv}=\mathbf e_u\mathbf e_v^\top+\mathbf e_v\mathbf e_u^\top$, where $\mathbf E_{uv}$ is a matrix with ones at entries $(u,v)$ and $(v,u)$ and zeros elsewhere, so $\mathbf A'-\mathbf E_{uv}$ is the adjacency matrix after removing link $(u,v)$. Then:
\begin{equation}
    \Delta\Psi(\omega_{uv})
    =
    g(\widehat{\mathcal R})
    \left[
    \lambda_{\max}(\mathbf A')-\lambda_{\max}(\mathbf A'-\mathbf E_{uv})
    \right].
    \label{eq:benefit_edge}
\end{equation}

For throttling $\omega_{v,\eta}^{\mathrm{thr}}$, the topology is unchanged and, since $z_v^*=0$, the marginal benefit is:
\begin{equation}
    \Delta\Psi(\omega_{v,\eta}^{\mathrm{thr}})
    =
    \lambda_{\max}(\mathbf A')
    \bigl[
    g(\widehat{\mathcal R})-g(\widehat{\mathcal R}-\eta\kappa_v)
    \bigr].
    \label{eq:benefit_throttle}
\end{equation}

Finally, SABER scores each feasible action by marginal benefit per unit cost:
\begin{equation}
    \mathrm{score}(\omega)=\frac{\Delta\Psi(\omega)}{c_\omega},
    \label{eq:score}
\end{equation}
with $c_\omega=c_v^{\mathrm{node}},c_{uv}^{\mathrm{edge}},c_v^{\mathrm{thr}}(\eta)$ for the three action types.

\begin{algorithm}[t]
\caption{SABER Algorithm}
\label{alg:saber}
\begin{algorithmic}[1]
\REQUIRE $\mathcal{G}=(V,E)$, $\{\kappa_v\}$, $\{c_v^{\mathrm{node}}\}$,
$\{c_{uv}^{\mathrm{edge}}\}$, $\{c_v^{\mathrm{thr}}(\eta)\}$, $\mathcal H$, $\mathcal V_I^0$, $B$, $g(\cdot)$.
\ENSURE $(\mathbf{x}^*,\mathbf{y}^*,\mathbf{z}^*)$ and $\widehat I_\infty$.

\STATE Initialize $\mathcal G' \leftarrow \mathcal G$,
$\mathcal V_I'\leftarrow\mathcal V_I^0$,
$\mathcal V_I \leftarrow \mathcal V_I^0$, $B'\leftarrow B$,
$\mathbf{x}^*\leftarrow \mathbf 0$, $\mathbf{y}^*\leftarrow \mathbf 0$,
$\mathbf{z}^*\leftarrow \mathbf 0$,
$\Omega \leftarrow
\{\omega_v:v\in V'\}
\cup
\{\omega_{uv}:(u,v)\in E'\}
\cup
\{\omega_{v,\eta}^{\mathrm{thr}}:
v\in \mathcal V_I',\ z_v^*=0,\ \eta\in\mathcal H\}$;

\STATE Compute $\widehat{\mathcal R}\leftarrow
\sum_{v\in \mathcal V_I'}(1-z_v^*)\kappa_v$,
$\Psi \leftarrow g(\widehat{\mathcal R})\lambda_{\max}(\mathbf A')$;

\WHILE{$B'>0$ and $\Omega\neq\emptyset$}

    \STATE $\Omega_{\mathrm{feas}}\leftarrow
    \{\omega\in\Omega:c_\omega\le B'\}$;

    \IF{$\Omega_{\mathrm{feas}}=\emptyset$}
        \STATE \textbf{break}
    \ENDIF

    \FOR{each $\omega\in\Omega_{\mathrm{feas}}$}
        \STATE $\Psi_\omega\leftarrow
         g(\widehat{\mathcal R}_\omega)
        \lambda_{\max}(\mathbf A'_\omega)$, 
        $\mathrm{score}(\omega)\leftarrow
        (\Psi-\Psi_\omega)/c_\omega$;
    \ENDFOR

    \STATE $\omega^*\leftarrow
    \arg\max_{\omega\in\Omega_{\mathrm{feas}}}
    \mathrm{score}(\omega)$;

    \IF{$\omega^*=\omega_v$ for some $v\in V'$}
        \STATE $V'\leftarrow V'\setminus\{v\}$,
        $\quad E'\leftarrow E'\setminus\{e\in E':v\in e\}$;
        \STATE $\mathcal V_I'\leftarrow \mathcal V_I'\setminus\{v\}$,
        $\quad x_v^*\leftarrow 1$;
    \ELSIF{$\omega^*=\omega_{uv}$ for some $(u,v)\in E'$}
        \STATE $E'\leftarrow E'\setminus\{(u,v)\}$,
        $\quad y_{uv}^*\leftarrow 1$;
    \ELSE
        \STATE Let $\omega^*=\omega_{v,\eta}^{\mathrm{thr}}$,
        $\quad z_v^*\leftarrow \eta$;
    \ENDIF

    \STATE $B'\leftarrow B'-c_{\omega^*}$;

    \STATE Update $\Omega \leftarrow
    \{\omega_v:v\in V'\}
    \cup
    \{\omega_{uv}:(u,v)\in E'\}
    \cup
    \{\omega_{v,\eta}^{\mathrm{thr}}:
    v\in \mathcal V_I',\ z_v^*=0,\ \eta\in\mathcal H\}$;

    \STATE $\widehat{\mathcal R}\leftarrow
    \sum_{v\in \mathcal V_I'}(1-z_v^*)\kappa_v$, $\;$ $\Psi\leftarrow
    g(\widehat{\mathcal R})\lambda_{\max}(\mathbf A')$;

\ENDWHILE

\STATE Construct $\mathbf A'$ and $\widetilde{\boldsymbol\kappa}$ from
$(\mathbf{x}^*,\mathbf{y}^*,\mathbf{z}^*)$;

\STATE Initialize $p_v^{(0)}\leftarrow 1-\epsilon$ if $v\in\mathcal V_I'$,
and $p_v^{(0)}\leftarrow \epsilon$ otherwise;

\STATE $k\leftarrow 0$;

\REPEAT
    \STATE $\mathbf p^{(k+1)}\leftarrow \mathcal T(\mathbf p^{(k)})$ using~\eqref{eq:fp_map}, $\quad$ $k\leftarrow k+1$;
\UNTIL{$\|\mathbf p^{(k)}-\mathbf p^{(k-1)}\|_\infty\le\epsilon_{\mathrm{fp}}$};

\STATE $\widehat I_\infty\leftarrow \mathbf 1^\top \mathbf p^{(k)}$;

\RETURN $(\mathbf{x}^*,\mathbf{y}^*,\mathbf{z}^*,\widehat I_\infty)$.
\end{algorithmic}
\end{algorithm}

\begin{lemma}
\label{lem:saber_guarantee}
Along the SABER iterations, the propagation-risk surrogate is non-increasing: $\Psi(\mathcal G'_{t+1},\widehat{\mathcal R}_{t+1}) \le \Psi(\mathcal G'_t,\widehat{\mathcal R}_t)$, with strict inequality whenever the selected action satisfies $\Delta\Psi(\omega^*)>0$. Moreover, if SABER terminates at $(\mathcal G',\widehat{\mathcal R})$ with $\frac{\beta_0}{\gamma} \Psi(\mathcal G',\widehat{\mathcal R})<1$, then $\mathcal R_{\mathrm{eff}}<1$ for the residual seed set, and the DFE of the residual propagation dynamics is locally asymptotically stable.
\end{lemma}

\begin{proof}
Firstly, for node protection, the residual adjacency matrix is a principal submatrix of the current adjacency matrix. By eigenvalue interlacing, node removal cannot increase $\lambda_{\max}(\mathbf A')$. 

Secondly, for link removal, the resulting adjacency matrix is entrywise no greater than $\mathbf A'$. By the monotonicity of the spectral radius of nonnegative matrices, link removal cannot increase $\lambda_{\max}(\mathbf A')$ either. Resource throttling leaves the adjacency matrix unchanged.

Finally, node protection and resource throttling cannot increase $\widehat{\mathcal R}$, while link removal leaves it unchanged. Since $g$ is nondecreasing, both factors of the propagation-risk surrogate are non-increasing under each defense action. It follows that:
\begin{equation}
    \Psi(\mathcal G'_{t+1},\widehat{\mathcal R}_{t+1})
    \le
    \Psi(\mathcal G'_t,\widehat{\mathcal R}_t),
\end{equation}
with strict inequality whenever $\Delta\Psi(\omega^*)>0$.

At termination, the effective reproduction number at the residual seed snapshot satisfies:
\begin{equation}
    \mathcal R_{\mathrm{eff}}
    =
    \frac{\beta_0}{\gamma}
    g(\widehat{\mathcal R})
    \lambda_{\max}(\mathbf A')
    =
    \frac{\beta_0}{\gamma}
    \Psi(\mathcal G',\widehat{\mathcal R}).
\end{equation}
Hence, the stated condition implies $\mathcal R_{\mathrm{eff}}<1$. Furthermore, since $g(\widehat{\mathcal R})\ge g(0)=1$, we obtain:
\begin{equation}
    \frac{\beta_0}{\gamma}
    \lambda_{\max}(\mathbf A')
    \le
    \frac{\beta_0}{\gamma}
    \Psi(\mathcal G',\widehat{\mathcal R})
    <1.
\end{equation}
Therefore, by Proposition~\ref{prop:threshold}, the residual DFE is locally asymptotically stable.
\end{proof}

\subsubsection{Post-Defense Steady-State Recovery}
SABER uses $\Psi$ only as a fast surrogate for action selection. After applying the selected actions, SABER estimates the original objective \eqref{prob:active-cyber-defense-problem} through fixed-point evaluation of the residual compute-enhanced propagation dynamics, yielding the post-defense estimate $\widehat I_\infty$. Given residual adjacency matrix $\mathbf A'$ and effective capacities $\widetilde{\boldsymbol\kappa}$, the residual propagation dynamics are:
\begin{equation}
    \dot p_v
    =
    \beta_0 g\!\left(\widetilde{\boldsymbol\kappa}^{\top}\mathbf p\right)
    (1-p_v)(\mathbf A'\mathbf p)_v
    -
    \gamma p_v,
    \qquad v\in V',
    \label{eq:residual_ode}
\end{equation}
where $(\mathbf A'\mathbf p)_v=\sum_u a'_{uv}p_u$. 

Let $s_v(\mathbf p) \triangleq \beta_0 g(\widetilde{\boldsymbol\kappa}^{\top}\mathbf p) (\mathbf A'\mathbf p)_v$. At equilibrium, $s_v(\mathbf p)(1-p_v)=\gamma p_v$, so $p_v=s_v(\mathbf p)/(\gamma+s_v(\mathbf p))$. Hence the equilibrium satisfies $\mathbf p=\mathcal T(\mathbf p)$, with:
\begin{equation}
    \mathcal T_v(\mathbf p)
    =
    \frac{
    \beta_0 g(\widetilde{\boldsymbol\kappa}^{\top}\mathbf p)
    (\mathbf A'\mathbf p)_v
    }
    {
    \gamma+
    \beta_0 g(\widetilde{\boldsymbol\kappa}^{\top}\mathbf p)
    (\mathbf A'\mathbf p)_v
    } .
    \label{eq:fp_map}
\end{equation}

Related to Yates' standard interference function framework~\cite{yates1995framework, tan2013fast}, this fixed-point formulation is instead analyzed via monotone-lattice theory because the compute-coupled gain may induce multiple equilibria. Starting from the seed-conditioned initialization $\mathbf p^{(0)}$, SABER iterates $\mathbf p^{(k+1)}=\mathcal T(\mathbf p^{(k)})$ until $\|\mathbf p^{(k+1)}-\mathbf p^{(k)}\|_\infty\le\epsilon_{\mathrm{fp}}$, sets $\widehat I_\infty=\mathbf 1^\top\mathbf p^{(k+1)}$, and next establishes the existence of extremal equilibria.

\begin{theorem}
\label{lem:tarski}
Let $\mathcal T$ be defined by~\eqref{eq:fp_map} on $[0,1]^{|V'|}$ for the residual network $\mathcal G'$ with effective capacities $\widetilde{\boldsymbol\kappa}\ge\mathbf 0$, under Assumption~\ref{asmp:gain}. Then $\mathcal T$ is a monotone self-map of the complete lattice $([0,1]^{|V'|},\le)$, where $\le$ denotes the componentwise order. Moreover:
\begin{enumerate}
    \item The fixed-point set of $\mathcal T$ is nonempty and forms a complete lattice. In particular, a least fixed point $\mathbf p^{\min}$ and a greatest fixed point $\mathbf p^{\max}$ exist, with $\mathbf p^{\min}=\mathbf 0$ (DFE).

    \item The iteration $\mathbf p^{(k+1)}=\mathcal T(\mathbf p^{(k)})$ initialized at $\mathbf p^{(0)}=\mathbf 1$ is monotonically non-increasing and converges to $\mathbf p^{\max}$.
\end{enumerate}
\end{theorem}

\begin{proof}
The set $[0,1]^{|V'|}$ with componentwise order is a complete lattice. For any $\mathbf p\in[0,1]^{|V'|}$, since $\mathbf A'\ge\mathbf 0$, $\widetilde{\boldsymbol\kappa}\ge\mathbf 0$, and $g(\cdot)\ge g(0)=1$, we have:
\begin{equation}
    s_v(\mathbf p)
    =
    \beta_0 g(\widetilde{\boldsymbol\kappa}^{\top}\mathbf p)
    (\mathbf A'\mathbf p)_v
    \ge 0.
\end{equation}
Thus,
\begin{equation}
    \mathcal T_v(\mathbf p)
    =
    \frac{s_v(\mathbf p)}{\gamma+s_v(\mathbf p)}
    \in[0,1),
\end{equation}
so $\mathcal T$ is a self-map on $[0,1]^{|V'|}$.

Next, if $\mathbf p\le\mathbf q$, then $(\mathbf A'\mathbf p)_v\le(\mathbf A'\mathbf q)_v$ and $g(\widetilde{\boldsymbol\kappa}^{\top}\mathbf p) \le g(\widetilde{\boldsymbol\kappa}^{\top}\mathbf q)$ by Assumption~\ref{asmp:gain}. Hence $s_v(\mathbf p)\le s_v(\mathbf q)$. Since $s\mapsto s/(\gamma+s)$ is strictly increasing on $[0,\infty)$, we obtain $\mathcal T(\mathbf p)\le\mathcal T(\mathbf q)$. Thus, $\mathcal T$ is a monotone self-map of a complete lattice.

By Tarski's fixed-point theorem~\cite{tarski1955lattice}, the fixed-point set of $\mathcal T$ is nonempty and forms a complete lattice, with least and greatest fixed points. Since $\mathcal T(\mathbf 0)=\mathbf 0$ and $\mathbf 0$ is the minimum element of $[0,1]^{|V'|}$, the DFE is the least fixed point, i.e., $\mathbf p^{\min}=\mathbf 0$. For the iteration initialized at $\mathbf p^{(0)}=\mathbf 1$, we have $\mathcal T(\mathbf 1)\le\mathbf 1$. By monotonicity and induction:
\begin{equation}
    \mathcal T^{k+1}(\mathbf 1)
    \le
    \mathcal T^k(\mathbf 1),
    \qquad k\ge0.
\end{equation}

Thus, the sequence $\{\mathcal T^k(\mathbf 1)\}_{k\ge0}$ is monotonically non-increasing and bounded below by $\mathbf 0$, so it converges componentwise to some $\bar{\mathbf p}\in[0,1]^{|V'|}$. Since the maps $\mathbf p\mapsto\mathbf A'\mathbf p$ and $\mathbf p\mapsto g(\widetilde{\boldsymbol\kappa}^{\top}\mathbf p)$ are continuous, their product defining $s_v(\mathbf p)$ is continuous. Moreover, $\gamma+s_v(\mathbf p)>0$, so $\mathcal T$ is continuous. Taking limits in $\mathbf p^{(k+1)}=\mathcal T(\mathbf p^{(k)})$ gives $\bar{\mathbf p}=\mathcal T(\bar{\mathbf p})$.

Finally, for any fixed point $\mathbf z\in\mathrm{Fix}(\mathcal T)$, we have $\mathbf z\le\mathbf 1$. By monotonicity:
\begin{equation}
    \mathbf z
    =
    \mathcal T^k(\mathbf z)
    \le
    \mathcal T^k(\mathbf 1),
    \qquad k\ge0.
\end{equation}
Letting $k\to\infty$ yields $\mathbf z\le\bar{\mathbf p}$. Hence $\bar{\mathbf p}$ dominates all fixed points and equals the greatest fixed point $\mathbf p^{\max}$.
\end{proof}

Theorem~\ref{lem:tarski} characterizes the extremal equilibria of the residual propagation dynamics and establishes convergence from the all-one initialization. In practice, SABER uses a seed-conditioned initialization to numerically estimate the post-defense equilibrium.

\section{Numerical Experiments}

\begin{table}[t]
\centering
\caption{Experiment parameters.}
\label{tab:sim_params}
\renewcommand{\arraystretch}{1.2}
\begin{tabular*}{0.97\columnwidth}{@{\extracolsep{\fill}}lcccc@{}}
\toprule
Parameter & Value / Setting \\
\midrule
Network topologies & BA, ER, WS, HK \\
Network size & $n=150$ \\
Compute-node fraction & $\rho_C=0.15$ \\
Compute capacity & $\kappa_v\sim\mathrm{Unif}[1,4]$ \\
Remediation rate & $\gamma=1$ \\
Gain function &
$g(\mathcal R)=1+\alpha\log(1+\mathcal R/\mathcal R_{\mathrm{ref}})$ \\
Reference compute & $\mathcal R_{\mathrm{ref}}=1$ \\
Budget range & $B\in[0,40]$ \\
Defense costs &
$c^{\mathrm{node}}=1$, $c^{\mathrm{edge}}=1$, $c^{\mathrm{thr}}=0.5$ \\
Throttling intensity & $\eta=0.5$ \\
Fixed-point tolerance & $\epsilon_{\mathrm{fp}}=10^{-3}$ \\
\bottomrule
\end{tabular*}
\end{table}

\subsection{Experimental Setup}
\label{subsec:exp_setup}
We evaluate the proposed compute-enhanced AI worm model and SABER on synthetic communication and dependency networks. Unless otherwise specified, we set $\gamma=1$ and use $g(\mathcal R)=1+\alpha\log(1+\mathcal R/\mathcal R_{\mathrm{ref}})$ with $\mathcal R_{\mathrm{ref}}=1$. A fraction $\rho_C=0.15$ of nodes are compute nodes with $\kappa_v\sim\mathrm{Unif}[1,4]$, while the remaining nodes have zero compute capacity. We consider Barab\'asi--Albert (BA), Erd\H{o}s--R\'enyi (ER), Watts--Strogatz (WS), and Holme--Kim (HK) graphs. We set $m=2$ for BA and HK, $p=0.06$ for ER, and mean degree $4$ with rewiring probability $0.1$ for WS. For budget-response experiments, $\beta_0$ is scaled by the spectral radius so that all topologies begin in comparable supercritical regimes. Table~\ref{tab:sim_params} summarizes the main settings.

At the defense decision time, the observed seed set $\mathcal V_I^0$ contains selected compute nodes and several of their neighbors, representing an outbreak that has already compromised compute-capable hosts. After defense, the residual seed set $\mathcal V_I'=\mathcal V_I^0\cap V'$ defines the initial state $\mathbf p^0$. We then compute the resulting steady-state infection under the true compute-enhanced dynamics using~\eqref{eq:fp_map}.

\textit{Metrics.}
Our primary metric is the normalized steady-state infection level $I_\infty/n$. We also report the post-defense effective reproduction number $\mathcal R_{\mathrm{eff}}$ to determine whether the residual system lies below the local DFE threshold. We further report the selected action mix, the fraction of protected nodes that are compute nodes, and the number of throttling actions.

\textit{Baselines.}
We compare SABER with two adapted baselines:
\begin{itemize}[leftmargin=*]
    \item NetShield~\cite{chen2016node} is a topology-only spectral immunization method that protects $k=\lfloor B/c^{\mathrm{node}}\rfloor$ nodes using the shield-value score. It targets reductions in $\lambda_{\max}(\mathbf A')$ but ignores compute resource, link removal, and throttling.

    \item SIS-Resource~\cite{preciado2014optimal} allocates corrective resources to increase recovery rates and reduce the spectral abscissa of linearized constant-rate SIS dynamics. It captures recovery-rate control but not compute-enhanced feedback, topology modification, or throttling.
\end{itemize}

For fairness, all methods are evaluated under the same compute-enhanced post-defense dynamics, making their $I_\infty/n$ values directly comparable.

\subsection{Experimental Results}

\begin{figure}[t]
    \centering
    \includegraphics[width=0.5\textwidth, trim={0pt 3pt 0pt 1pt}, clip]
    {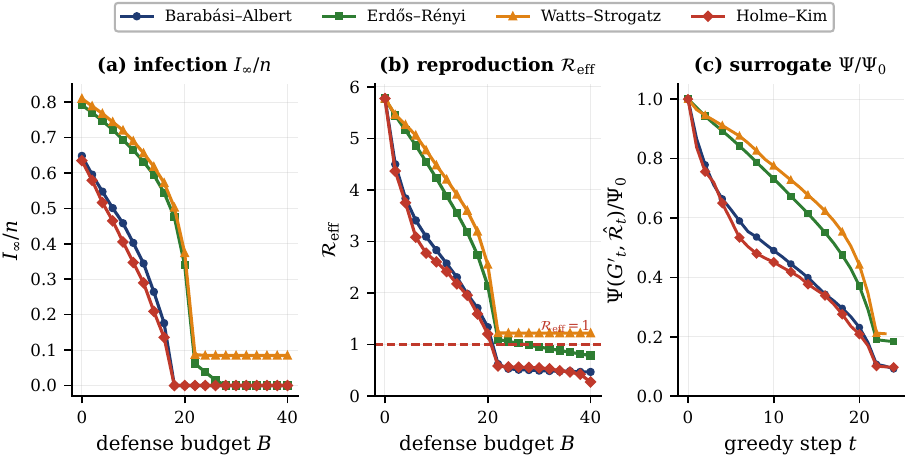}
    \caption{Budget response and greedy progression of SABER across four network topologies. (a) and (b) report the normalized steady-state infection $I_\infty/n$ and the effective reproduction number $\mathcal R_{\mathrm{eff}}$, respectively, versus defense budget. (c) shows the normalized surrogate along the greedy iterations.}
    \label{fig:budget_response}
\end{figure}

\begin{figure}[t]
    \centering
    \includegraphics[width=0.49\textwidth, trim={0pt 3pt 0pt 1pt}, clip]{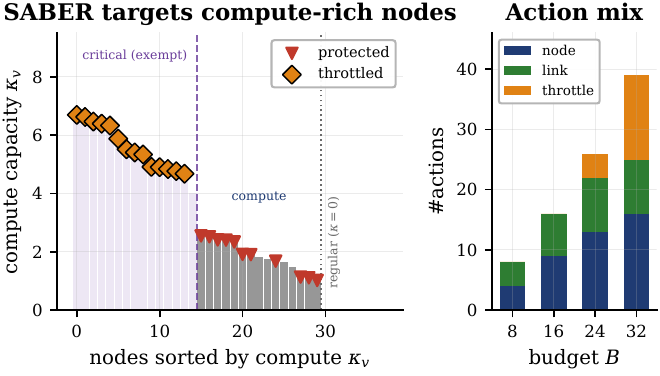}
    \caption{Compute-aware targeting and action mix of SABER. The left panel shows that SABER protects compute-rich nodes and throttles critical compute nodes that cannot be removed. The right panel reports the resulting mix of node, link, and throttling actions as the budget increases.}
    \label{fig:compute_targeting}
\end{figure}

\begin{figure}[t]
    \centering
    \includegraphics[width=0.5\textwidth]
    {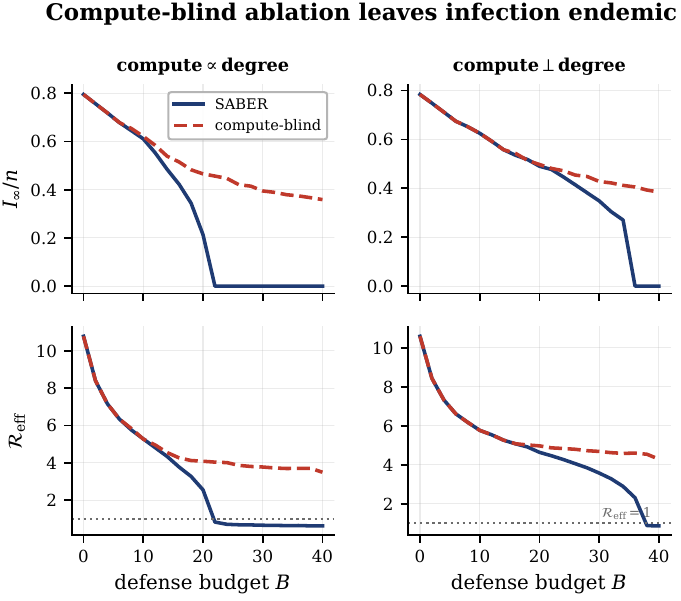}
    \caption{Ablation of compute-enhanced scoring. SABER is compared with a compute-blind variant that sets $g\equiv1$ and scores actions only through $\lambda_{\max}(\mathbf A')$. The left column uses degree-correlated compute placement ($\kappa_v\propto d_v$), while the right column uses degree-decoupled placement ($\kappa_v\perp d_v$). In both settings, SABER eliminates the outbreak and reduces $\mathcal R_{\mathrm{eff}}$ to or below one, whereas the compute-blind variant leaves a persistent endemic state.}
    \label{fig:compute_blind_ablation}
\end{figure}

\subsubsection{Budget Response of SABER}
Fig.~\ref{fig:budget_response} (a) and (b) show that increasing the defense budget consistently reduces both $I_\infty/n$ and $\mathcal R_{\mathrm{eff}}$ across all topologies. BA and HK exhibit earlier and sharper reductions, reflecting the high impact of defending structurally critical nodes and links. ER requires a larger budget to cross the $\mathcal R_{\mathrm{eff}}=1$ threshold, while WS remains slightly above the threshold and retains a small endemic infection level within the tested budget. Fig.~\ref{fig:budget_response} (c) shows that the normalized surrogate $\Psi(\mathcal G'_t,\widehat{\mathcal R}_t)/\Psi_0$ decreases monotonically along the greedy steps, consistent with Lemma~\ref{lem:saber_guarantee}. The steeper early decline on BA and HK indicates that scale-free topologies offer a few high-impact defense actions, whereas ER and WS graphs require more gradual risk reduction.

\subsubsection{Compute-Enhanced Targeting and Action Mix}
Fig.~\ref{fig:compute_targeting} examines the defenses selected by SABER. The left panel sorts nodes by compute capacity $\kappa_v$ and marks the selected node-protection and throttling actions. SABER prioritizes compute-rich nodes because they contribute directly to the compromised compute risk $\widehat{\mathcal R}$ and hence to the adaptive gain $g(\widehat{\mathcal R})$. For selected compute nodes that are not removed, SABER applies resource throttling, reducing their effective compute contribution while preserving network connectivity. The right panel shows that SABER uses all three defense classes, with the action mix changing with the budget.

\subsubsection{Compute-Enhanced Ablation}
Fig.~\ref{fig:compute_blind_ablation} compares SABER with a compute-blind variant that sets $g\equiv1$ in the same greedy framework, considering only $\lambda_{\max}(\mathbf A')$. We evaluate both degree-correlated and degree-decoupled compute placements. In both cases, SABER eliminates the outbreak and drives $\mathcal R_{\mathrm{eff}}$ to or below one, whereas the compute-blind variant leaves a substantial endemic infection level. These results highlight the importance of compute-aware containment.

\begin{figure}[t]
    \centering
    \includegraphics[width=0.5\textwidth]{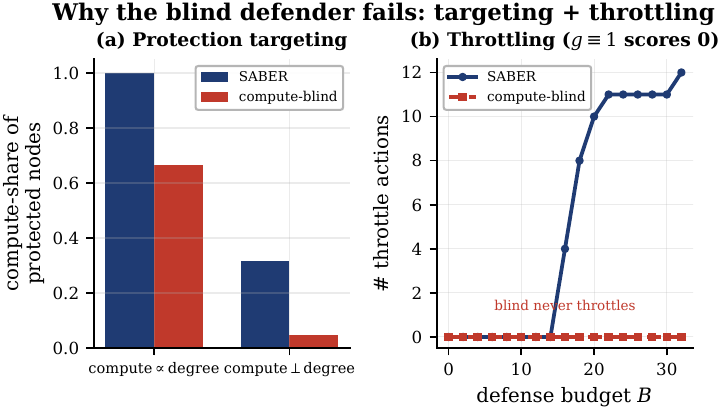}
    \caption{Mechanism of compute-enhanced containment. The left panel shows the compute-node share among protected nodes, and the right panel reports throttling actions versus budget. By accounting for compromised compute, SABER better targets compute nodes and activates throttling, whereas the compute-blind variant relies only on topology.}
    \label{fig:ablation_mechanism}
\end{figure}

\begin{figure}[t]
    \centering
    \includegraphics[width=0.5\textwidth]{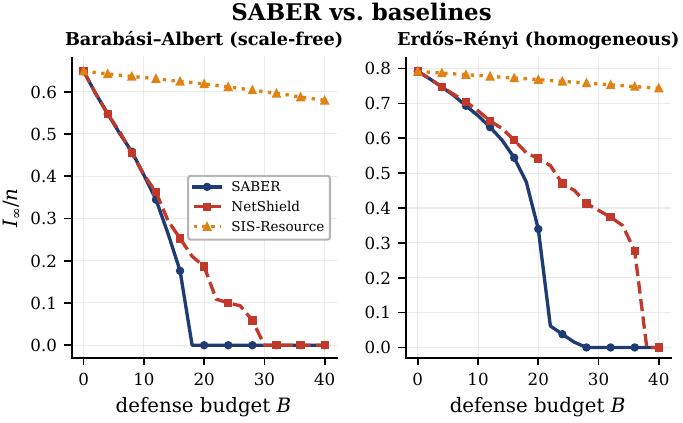}
    \caption{Comparison with two adapted baselines on BA and ER networks. SABER eliminates the outbreak with substantially smaller budgets than NetShield, while SIS-Resource leaves a persistent endemic state.}  
    \label{fig:baseline_comparison}
\end{figure}

\subsubsection{Mechanism of Compute-Enhanced Containment}
Fig.~\ref{fig:ablation_mechanism} further explains why compute-enhanced scoring improves containment. The left panel shows that SABER selects a larger fraction of compute nodes than the compute-blind variant, especially when compute capacity is decoupled from degree. This indicates that the surrogate $g(\widehat{\mathcal R})\lambda_{\max}(\mathbf A')$ steers defenses toward nodes that contribute to the adaptive gain, rather than only toward topologically central nodes. The right panel shows that SABER activates resource throttling as the budget increases, while the compute-blind variant selects no throttling actions in the tested settings, as throttling does not reduce the topology-only score $\lambda_{\max}(\mathbf A')$. These results explain the persistent endemic infection observed for the compute-blind variant in Fig.~\ref{fig:compute_blind_ablation}.

\subsubsection{Comparison with Baselines}
Fig.~\ref{fig:baseline_comparison} compares SABER with NetShield and SIS-Resource. NetShield represents topology-only spectral node immunization, while SIS-Resource represents classical constant-rate SIS resource allocation. For fairness, all methods are evaluated under the true compute-enhanced AI worm propagation dynamics after their defense decisions are applied. On the BA graph, NetShield initially tracks SABER because compute-rich nodes are partly aligned with topological hubs, but SABER eliminates infection with a smaller budget by also accounting for compromised compute and throttling. On the ER graph, where topology is more homogeneous, the advantage of SABER becomes more pronounced: NetShield requires substantially larger budget, while SIS-Resource leaves a high endemic level.

\begin{table}[t]
\centering
\caption{Steady-state infection $I_\infty/n$ under each defense on
representative BA and ER instances ($n{=}150$, $\mathcal{R}_0{=}1.5$). $B^\star$ is the smallest budget that eliminates the outbreak ($I_\infty/n<0.01$); ``--'' denotes no elimination for $B\le 40$. Best per column in bold.}
\label{tab:baselines}
\small\setlength{\tabcolsep}{4.6pt}
\begin{tabular}{llccccc}
\toprule
Topo. & Method & $B^\star$ & $B{=}10$ & $B{=}20$ & $B{=}30$ & $B{=}40$ \\
\midrule
\multirow{3}{*}{BA}
 & \textbf{SABER} & \textbf{18} & \textbf{0.40} & \textbf{0.00} & \textbf{0.00} & \textbf{0.00} \\
 & NetShield      & 30 & \textbf{0.40} & 0.19 & \textbf{0.00} & \textbf{0.00} \\
 & SIS-Resource   & -- & 0.63 & 0.62 & 0.60 & 0.58 \\
\midrule
\multirow{3}{*}{ER}
 & \textbf{SABER} & \textbf{28} & \textbf{0.67} & \textbf{0.34} & \textbf{0.00} & \textbf{0.00} \\
 & NetShield      & 38 & 0.68 & 0.54 & 0.39 & \textbf{0.00} \\
 & SIS-Resource   & -- & 0.78 & 0.77 & 0.76 & 0.74 \\
\bottomrule
\end{tabular}
\end{table}

\begin{figure*}[t]
    \centering
    \subfloat[Robustness across graph instances.]{
        \includegraphics[width=0.34\textwidth]
        {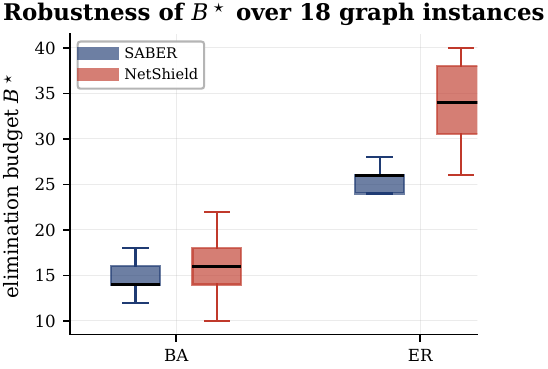}
        \label{fig:seed_variance}
    }
    \subfloat[Sensitivity to compute feedback.]{
        \includegraphics[width=0.32\textwidth]
        {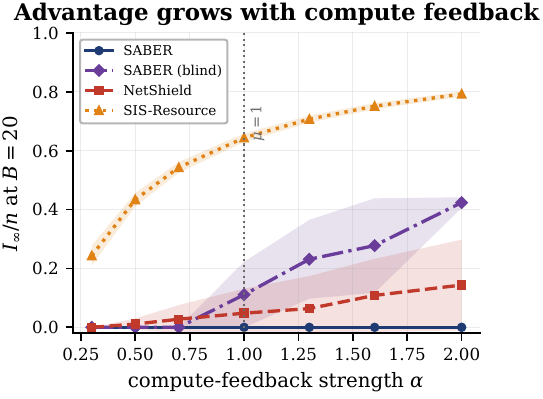}
        \label{fig:alpha_sensitivity}
    } 
    \subfloat[Post-defense infection dynamics.]{
        \includegraphics[width=0.285\textwidth]
        {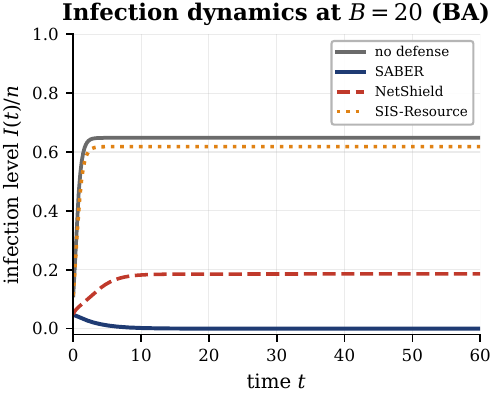}
        \label{fig:time_trajectories}
    }
    \caption{Robustness, feedback sensitivity, and infection dynamics of SABER.
    (a) Distribution of the minimum elimination budget $B^\star$ over independently generated BA and ER instances.
    (b) Steady-state infection at $B=20$ versus the feedback coefficient $\alpha$, which controls the amplification induced by compromised compute; the dashed line marks the nominal onset of strong feedback.
    (c) Infection trajectories on a BA network at $B=20$.}
    \label{fig:additional_validation}
\end{figure*}

Table~\ref{tab:baselines} further provides a quantitative comparison on representative BA and ER instances. SABER eliminates the outbreak with budgets of 18 and 28, respectively, compared with 30 and 38 for NetShield, corresponding to budget reductions of $40.0\%$ and $26.3\%$. At an intermediate budget of $B=20$, SABER reduces the normalized infection level to $0.00$ and $0.34$ on BA and ER graphs, respectively, compared with $0.19$ and $0.54$ under NetShield. This indicates that compute-aware defense improves infection suppression even before complete outbreak elimination on the ER graph. SIS-Resource fails to eliminate the outbreak for $B\le40$, leaving $I_\infty/n=0.58$ and $0.74$ at $B=40$. These results are consistent with the multi-instance trends reported later in Fig.~\ref{fig:seed_variance}, where SABER achieves lower elimination budgets across independently generated graphs.

\subsubsection{Robustness, Sensitivity, and Dynamic Behavior}
We further examine whether the advantage of SABER is robust to random graph realizations and compute-feedback strength, and illustrate how the resulting steady states emerge dynamically.

Fig.~\ref{fig:seed_variance} reports the minimum elimination budget $B^\star$ over 18 independent instances per topology. SABER exhibits a lower median budget and smaller dispersion than NetShield. On BA graphs, the median $B^\star$ decreases from $16$ for NetShield to $14$ for SABER, while on ER graphs it decreases from $34$ to $26$. The smaller inter-instance variation of SABER further indicates that its advantage is not caused by a favorable graph realization. In particular, the standard deviation of $B^\star$ is reduced from $3.5$ to $1.9$ on BA graphs and from $4.2$ to $1.2$ on ER graphs. 

Fig.~\ref{fig:alpha_sensitivity} evaluates the steady-state infection level at a fixed budget $B=20$ as the compute-feedback strength $\alpha$ increases. SABER eliminates the outbreak throughout the tested range, whereas the performance of compute-oblivious methods progressively deteriorates. When $\alpha$ increases to $2.0$, SABER still achieves $I_\infty/n=0$, while SABER (blind), NetShield, and SIS-Resource leave infection levels of $0.424$, $0.144$, and $0.792$, respectively. The widening gap beyond the marked feedback threshold demonstrates that explicitly accounting for compromised compute becomes increasingly important in the strong-feedback regime. 

Finally, Fig.~\ref{fig:time_trajectories} shows infection trajectories on a BA network. Without defense and under SIS-Resource, the infection rapidly converges to a high endemic state. NetShield reduces the endemic level but does not eliminate the outbreak, whereas SABER drives the infection monotonically toward zero. These trajectories confirm dynamic containment rather than merely a reduction in the local threshold metric.

\section{Conclusion}
\label{sec:conclusion}
This paper studied the propagation and containment of adaptive AI worms that acquire compute from compromised hosts. We developed a compute-enhanced SIS model showing that the local DFE threshold retains the classical spectral form, characterized seed-dependent amplification of the effective reproduction number, and demonstrated through a homogeneous reduction that strong compute feedback can induce bistability with a finite-seed tipping point. We formulated a budgeted active cyber defense problem jointly selecting node protection, link removal, and compute throttling, and developed the SABER algorithm using a topology--compute surrogate and post-defense fixed-point evaluation. Experiments across diverse network topologies showed that SABER substantially reduces steady-state infection and outperforms topology-only immunization, classical SIS resource allocation, and compute-blind variants, achieving outbreak elimination with up to $40\%$ less defense budget than topology-only immunization. These results highlight the importance of jointly controlling propagation connectivity and compromised compute for containing compute-enhanced AI worms.


\bibliographystyle{IEEEtran}
\bibliography{AIWorm}

\end{document}